\documentclass[letterpaper]{article}
\usepackage[T1]{fontenc}
\usepackage{arxiv}

\usepackage{graphicx}
\usepackage{amsmath,amssymb}
\usepackage{siunitx}
\usepackage{algorithm}
\usepackage{algorithmic}
\usepackage[super,sort&compress,comma]{natbib}
\usepackage{hyperref}
\hypersetup{
	colorlinks = true,
	allcolors = black,
	pdftitle = {Patterned Acoustic Intensity Distributions Towards In Situ Shear Wave Focusing},
	pdfauthor = {Scott Schoen Jr, Yuyang Gu, and Stanislav Emelianov},
	pdfkeywords = {Elastography, Field Design}
}
\usepackage{cleveref}

\crefname{equation}{Eq.}{Eqs.}
\Crefname{equation}{Equation}{Equations}

\crefname{table}{Table}{Tables}
\Crefname{table}{Table}{Tables}

\crefname{figure}{Fig.}{Figs.}
\Crefname{figure}{Figure}{Figures}

\crefname{section}{Sec.}{Secs.}
\Crefname{section}{Section}{Sections}

\crefname{subsection}{Sec.}{Secs.}
\Crefname{subsection}{Section}{Sections}
\crefname{subsubsection}{Sec.}{Secs.}
\Crefname{subsubsection}{Section}{Sections}

\usepackage[super,sort&compress, comma]{natbib}

\usepackage{tikz} 
\usetikzlibrary{arrows,scopes} 

\newcommand{\rc}{%
	\resizebox{!}{1.25ex}{%
		\begin{tikzpicture}[>=round cap]
			\clip (0.09em,-0.05ex) rectangle (0.61em,0.81ex);
			\draw [line width=.11ex, <->, rounded corners=0.13ex] (0.1em,0.1ex) .. controls (0.24em,0.4ex) .. (0.35em,0.8ex) .. controls (0.29em,0.725ex) .. (0.25em,0.6ex) .. controls (0.7em,0.8ex) and (0.08em,-0.4ex) .. (0.55em,0.25ex);
		\end{tikzpicture}%
	}%
}

\begin{document}
	\raggedbottom
	\frenchspacing
	
	\title{Patterned Acoustic Intensity Distributions Towards \textup{\textit{In Situ}} Shear Wave Focusing}
	
	\author{
		Scott Schoen Jr\\\
		School Electrical and Computer Engineering\\
		Georgia Institute of Technology \\
		Atlanta, GA USA \\
		\texttt{scottschoenjr@gatech.edu} \\
		\And
		Yuyang Gu \\
		Department of Mechnical engineering \\
		Binghamton University \\
		Binghamtom, NY USA
		\And
		Stanislav Emelianov \\
		School of Electrical and Computer Engineering and Coulter Department of Biomedical Engineering\\
		Georgia Institute of Technology and Emory University\\
		Atlanta, GA USA
	}
	
	\maketitle
	
	\vspace{-5mm}
	\begin{center}
		\begin{minipage}[]{0.685\textwidth}
			\small\textbf{%
				This work has been submitted to the IEEE for possible publication. 
				Copyright may be transferred without notice, after which this version may no longer be accessible.
			}
		\end{minipage}
	\end{center}
	\vspace{5mm}
	
	\begin{abstract}
		Shear wave elastography~(SWE) employs acoustic radiation force to generate mechanical waves, whose propagation is tracked to estimate their speed and quantify tissue stiffness. 
		However, the small displacements associated with shear wave propagation can limit measurement signal-to-noise ratio~(SNR), thereby compromising the accuracy and precision of shear wave speed estimates. 
		Here, we introduce patterned acoustic intensity distributions~(PAIDs), for designing acoustic radiation force fields with geometries that extend beyond conventional focused push beams. 
		First, field generation is modeled as a linear operator, whose singular modes are used to define complementary metrics of target-field attainability and effort. 
		We then use this framework to design a curved acoustic push field intended to focus shear waves, and develop a regularized optimization procedure to synthesize transmit waveforms for its realization. 
		Simulations demonstrated the tradeoff between field fidelity and achievable amplitude, and that a balanced field design increases shear wave particle velocity relative to conventional focusing and limits off-target effects. 
		The optimized field was implemented on a programmable ultrasound system and evaluated experimentally for SWE. 
		In tissue-mimicking inclusions, the curved PAID push increased shear-wave amplitude and improved contrast-to-noise ratio from 8.6 to 12.2 dB, with reduced variability in shear-wave speed estimates. 
		These results demonstrate that explicitly designing the spatial distribution of acoustic radiation force provides a means of controlling subsequent shear-wave propagation and offers a general framework for improving SWE measurements using conventional diagnostic arrays.
	\end{abstract}
	
	
	\section{Introduction}
	The ability of millisecond-duration acoustic pulses to impart radiation forces remotely and with sufficient amplitude to launch shear wave propagation in tissue is the basis of ultrasound~(US) shear wave elastography~(SWE).\cite{sarvazyan_shear_1998,palmeri_acoustic_2011}
	In the preceding decades, its proposal, refinement, and translation has enabled quantitative measurement of stiffness, without resort to less accessible technologies such as MRI.\cite{nightingale_acoustic_2011}
	SWE has seen widespread adoption in the diagnosis and staging of liver disease,\cite{ozturk_liver_2022} identification of tumor malignancy,\cite{woo_shear_2014,youk_shear-wave_2017} and evaluation of musculoskeletal injury.\cite{taljanovic_shear-wave_2017}
	However, its relatively low signal-to-noise ratio often stymies its ability to provide conclusive diagnoses.\cite{barr_shear-wave_2015,dumont_improving_2016}
	
	In SWE, a long-duration (typically milliseconds) acoustic transmission is emitted from the transducer to impart a radiation force -- termed the ``push pulse'' -- which induces a displacement in the tissue.
	Subsequently, the push pulse ceases and the deformation it imparted causes an elastic wave to propagate.
	The transducer then begins high frame rate (several kilohertz)  imaging of the resulting propagation, and from the tracked shear wavefronts, the shear velocity in the material may be estimated.
	However, the typical particle displacements associate with the shear propagation are small ($\sim$\SI{10}{\micro m}), and thus tracking is susceptible to noise and ambiguity.
	
	Several approaches for improving SWE signal-to-noise ratio have been proposed.
	Work on comb-push,\cite{song_comb-push_2012,song_comb-push_2013} ``supersonic'' (wherein push beams are focused at several depths sequentially),\cite{bercoff_supersonic_2004} steered and diverging wave assemblies and superposition,\cite{wightman_increasing_2025,hoyt_theoretical_2011} and Bessel beam superposition\cite{feng_shear_2021,gu_acoustic_2023} methods have shown that controlling the spatial structure of the mechanical source can improve shear-wave SNR, field of view, and depth penetration.
	However, the acoustic push fields used to generate these source distributions have generally remained combinations of conventional foci or conventional beams.
	Recently, mechanical sources (a concave piston), and imparted vortex phase fronts have been shown shear waves may be focused and generate higher SNRs and improve elastography measurements.\cite{cormack_focused_2024,cormack_focused_2026,jimenez_new_2020}
	However, these approach requires a secondary transducers for 2D mapping or dedicated hardware; therefore, an approach that could achieve such shear focusing via diagnostic probes alone would facilitate the clinical translation of this concept.

	Generation of focused shear waves \textit{in situ} from an US array requires considered specification of the phase and amplitude of each transducer element to generate the appropriate push geometry.
	Ultrasound field synthesis has long been formulated as an inverse problem, in which the elements' amplitudes and phases are selected to realize prescribed pressures at multiple control points. 
	Classical therapeutic-array methods have emphasized multi-focal field levels and drive-vector constraints, while recent formulations use precomputed propagation operators and constrained optimization to cover volumetric targets while suppressing off-target pressure.\cite{ebbini_multiple-focus_1989,hasslberger_rapid_2026} 
	Acoustic holography extends this concept to spatially-distributed amplitude and phase targets, using passive phase masks, active phased arrays, or hybrid systems designed through iterative propagation, time reversal, and gradient-based optimization.\cite{melde_holograms_2016,jimenez-gambin_holograms_2019,marzo_holographic_2015,fushimi_acoustic_2021,cox_acoustic_2019}
	Related optical methods include computer-generated holography and phase retrieval for magnitude-constrained field synthesis, and transmission-matrix approaches in which the singular vectors of a propagation operator define independently coupled spatial channels.\cite{miller_communicating_2000,fienup_phase_1982,popoff_measuring_2010,rotter_light_2017}
	
	This work builds on these field-synthesis principles and introduces patterned acoustic intensity distributions~(PAIDs) as a framework for designing source conditions for diagnostic arrays that generate prescribed fields, and demonstrate its application toward designing radiation force geometries to enable \textit{in situ} shear wave focusing. 
	We first formulate acoustic field generation as a finite-aperture linear operator and use its singular vectors to quantify target-field attainability and efficiency. 
	We then use this analysis to guide frequency selection and initialize a regularized optimization procedure for synthesizing practical push waveforms. 
	Finally, we evaluate the resulting acoustic and elastic fields numerically and demonstrate implementation on a programmable ultrasound platform.
	
	\section{Theory}
	Most diagnostic ultrasound probes comprise single row or elements that may be modeled as a finite, 1D aperture.
	The realization of a desired target pressure field $p_{\mathrm{target}}$ is subject to the physical limitations of propagation physics, principally diffraction.
	To understand better how these limitations affect the subspace of attainable distributions, we first consider an analytical model of the propagation, and define two metrics: one that describes the fundamental attainability of a given target field ($\eta$); and an effort metric ($E$) that quantifies the dependence of this attainability on normal modes with low inherent weighting.
	
	\subsection{Analytical Modeling of the Field}
	\label{sec:AnalyticalModeling}
	We consider 2D propagation\footnote{%
		We restrict our analyses herein to the 2D case to reduce computational burden, but the approach may be extended in a straightforward way via replacement of $G$ in \cref{eqn:2DGreensFunction} with the 3D Green's function $G = \operatorname{exp}{ik\rc}/\rc$, and such that now $H\in\mathbb{C}^{N_{x}N_{y}N_{z}\times N_{e}}$.%
	} %
	in a lossless homogeneous medium (i.e., governed by the Helmholtz equation) of waves radiated from a finite aperture $S = \{\boldsymbol{r}' = (x',z')\}$ (i.e., the transducer face).
	The field radiated by the array may be written
	\begin{align}
		p(\boldsymbol{r}, \boldsymbol{r}')
		=
		-2i\omega\rho_{0}\int_{S}{G(\boldsymbol{r}, \boldsymbol{r}')\,u(\boldsymbol{r}')\,\mathrm{d}S}\,,
		\label{eqn:GenericFieldGreens}
	\end{align}
	where $G$ is the Green's function and $u$ is the normal particle velocity [i.e., $u(\boldsymbol{r}') = \boldsymbol{u}(\boldsymbol{r}')\cdot\hat{\boldsymbol{n}}$, where $\hat{\boldsymbol{n}}$ is the local normal vector; as we are considering only linear arrays herein, it can be read that $u = u_{z}$ throughout].
	As the controllable aperture comprises $N_{e}$ discrete elements, we can model the generated field as
	\begin{align}
		\boldsymbol{p}
		&=
		H\boldsymbol{u}\,,
		\label{eqn:FieldProjection}
	\end{align}
	where $\boldsymbol{u}$ is the vector of \emph{normal} particle velocities for each transducer element, $H \in \mathbb{C}^{N_{x}N_{z} \times N_{e}}$ is a matrix modeling the forward acoustic propagation, where
	\begin{align}
		H_{mn}
		&=
		G(\boldsymbol{r}_{m}, \boldsymbol{r}_{n}')
		=
		\frac{i}{4}H_{0}^{(1)}(k\rc_{mn})\,.
		\label{eqn:2DGreensFunction}
	\end{align}
	where $\rc_{mn} = |\boldsymbol{r}_{m} - \boldsymbol{r}'_{n}|$, i.e., it is the distance from element $n$ to the $m^{\text{th}}$ field point.
	\Cref{eqn:FieldProjection,eqn:2DGreensFunction} thus provide a computationally efficient means of modeling the field generated by the array with a given complex source condition $\boldsymbol{u}$.
	To account for element directivity in the forward modeling, each element is modeled as $N = 15$ sub-elements with matching amplitude and phase.
	
	\subsection{Field Metrics}
	\label{sec:AttainableSubspace}
	We can note from \cref{eqn:FieldProjection} that the physically realizable set of pressure fields is the column space of $H$.
	Consider now the singular value decomposition~(SVD) of $H$:
	\begin{align}
		H = U\Sigma V^{\dagger}\,,
		\label{eqn:SVDDefinition}
	\end{align}
	where $(\cdot)^{\dagger}$ represents the conjugate transpose.
	From \cref{eqn:FieldProjection,eqn:SVDDefinition} then,
	\begin{align}
		p 
		&= 
		\left(U\Sigma V^{\dagger}\right)\,\boldsymbol{u}
		=
		U\Sigma \left(V^{\dagger}\,\boldsymbol{u}\right)
		=
		U\Sigma\tilde{u}\,.
	\end{align}
	where $\tilde{u} \equiv V^{\dagger}\,\boldsymbol{u}$\,.
	Then, since $\Sigma$ is diagonal, we have
	\begin{align}
		p 
		&= 
		\sum_{n}{\sigma_{n}\tilde{u}_{n}U_{n}}\,.
		\label{eqn:SingularVectorSummation}
	\end{align}
	Thus $p$ must be a weighted sum of the singular vectors (i.e., field modes) $U_{n}$, with the relative accessibility of each mode is quantified by the associated singular value $\sigma_{n}$.
	This formulation is analogous to the orthogonal modes for optical communications proposed by Miller,\cite{miller_communicating_2000} and to the decomposition of the time-reversal operator for improved focusing described by Prada and Fink.\cite{prada_eigenmodes_1994}
	
	The interpretation of the decomposition of $H$ as field modes is useful conceptually, as it may be interpreted as quantifying the how efficiently a target distribution may be generated.
	Because the field is harmonic, the mean acoustic intensity $I\propto |p|^{2}$, and we will treat the phase as arbitrary.\footnote{%
		Strictly, the acoustic intensity is $\boldsymbol{I} = 
		\operatorname{Re}{\frac12p\boldsymbol{u}^{*}} 
		=
		(2\omega\rho)^{-1}\operatorname{Im}{p^{*}\nabla p}$.
		For a harmonic field with $p = ae^{i\phi}$, then $\boldsymbol{I} = (a^{2}/2\omega \rho)\nabla\phi$.
		For diagnostic arrays, the phase gradient $\nabla\phi = (\omega/c)(\sin{\theta}\,\boldsymbol{e}_{x} + \cos{\theta}\,\boldsymbol{e}_{z}) \simeq (\omega/c)\,\boldsymbol{e}_{z}$; thus the phase variation is largely in the axial direction, provided the steering angle $\theta$ is small; for the L7-4 array $\theta_{\mathrm{max}} \sim 0.15$ to avoid grating lobes.
		Thus $\boldsymbol{I} \simeq (ka^{2}/2\omega \rho)\boldsymbol{e}_{z} \propto |p|^{2}/2\rho c$ (i.e., the plane wave approximation is valid).
		For larger or more densely sampled apertures, this phase subtlety will become relevant.
	}
	Thus, for a given amplitude target, the best-case realization, given the constraints of the array geometry, is the one whose phase $\phi_{t}$ minimizes
	\begin{align}
		\frac{%
			\operatorname{min}_{\phi}{\|\boldsymbol{p}_{\mathrm{target}} - \boldsymbol{p}_{\mathrm{proj}}\|^{2}}%
		}{%
			\|\boldsymbol{p}_{\mathrm{target}}\|^{2}%
		}\,,
	\end{align}
	where
	\begin{align}
		\boldsymbol{p}_{\mathrm{proj}}
		&=
		UU^{\dagger}\,\boldsymbol{p}_{\mathrm{target}}\,.
	\end{align}
	Let $\boldsymbol{p}_{\mathrm{target}} = \boldsymbol{a}_{t}\odot e^{i\boldsymbol{\phi}_{t}}$, where $\odot$ indicates element-wise multiplication.
	We can write an attainability metric $\eta$ as
	\begin{align}
		\eta
		\equiv
		1
		-
		\frac{%
			\min_{\boldsymbol{p}\in\operatorname{span}{U}}{\| |\boldsymbol{p}| - \boldsymbol{a}_{t}\|^{2}}%
		}{%
			\|\boldsymbol{a}_{t}\|^{2}%
		}\,.
		\label{eqn:Attainability}
	\end{align}
	Amplitude fields with $\eta = 1$ will be exactly achievable with the transmitting aperture, while lower scores indicate a less faithful reproduction is possible, given the problem geometry.
	
	While \cref{eqn:Attainability} describes the portion of a target distribution that lies within the subspace of the field modes $U_{n}$, fields that require large relative weighting of modes with low singular values $\sigma_{n}$ will be inefficient to realize.
	Thus we also define an ``effort'' associated with a target intensity, which penalizes large contributions from these weaker modes:
	\begin{align}
		E
		\equiv
		\sum_{n}{
			\frac{%
				\| U_{n}^{\dagger}\boldsymbol{p}_{\mathrm{target}}\|^{2}
			}{%
				\sigma_{n}^{2}
			}
		}\,.
		\label{eqn:Effort}
	\end{align}
	We note that $E$ is not directly a measure of the power in watts required to generate the field (which will depend on the impulse response and electrical efficiency of the device); rather it provides a more fundamental measure of the efficiency of generating a field, compared to how closely it couples into dominant field modes, and in turn the relative energy needed to attain it.
	In short, $\eta$ quantifies how technically possible it is to generate a field, while $E$ quantifies whether it is worth it. 
	
	\section{Methods}
	The attainability ($\eta$) and effort ($E$) parameters enable design of fields to best approximate a target use case.
	Once identified, this field must be mapped to a source condition, and then realized.
	This section describes the design and optimization of the source condition to achieve a curved push pulse as $\boldsymbol{p}_{\mathrm{target}}$, and the simulations and experiments to investigate its efficacy in achieving higher SNRs.
	
	\begin{figure}[!htb]
		\centering
		\includegraphics[width=\linewidth,height=0.60\textheight,keepaspectratio]{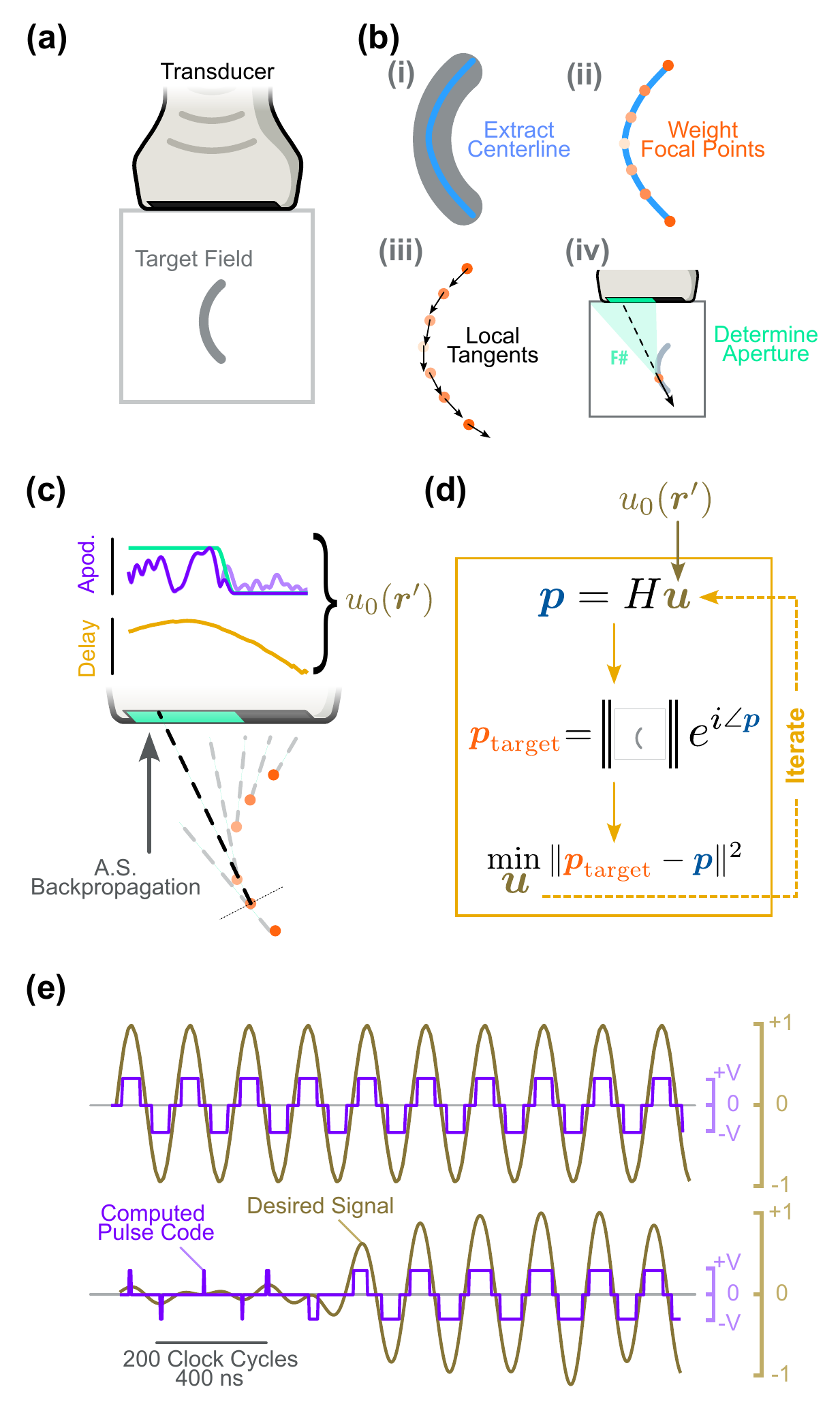}
		\caption{Process for Optimized PAIDs.
			\textbf{(a)}~First a target field is defined in space.%
			\textbf{(b)}~Given the field, (i)~centerline of each region is identified, and (ii)~evenly-spaced focal points are defined and weighted based on their depth and axial density.
			Then, (iii)~local tangents are drawn and (iv)~used to identify the active aperture from these points.
			\textbf{(c)}~For each focal point, a point source is modeled and the angular spectrum method is used to back-propagate the field to the transducer face, where the identified apodization from (b.iv) is applied to determine the initial source condition $\boldsymbol{u}_{0}(\boldsymbol{r}')$.
			\textbf{(d)}~Finally, the source condition is optimized by iteratively solving the least squares problem.
			Each step is performed for each frequency component and the final transmit time series is the coherent sum of each component.
			\textbf{(e)}~Once the time-series transmit signals (gold) are computed for the desired target field, they are converted to \texttt{cStates} (purple) for use on the Verasonics system.
			Here we show the \texttt{cStates} approximation of the total waveforms for a sinusoidal signal (top) and an arbitrary signal (bottom).
		}
		\label{fig:FocusingSteps}
	\end{figure}
	\subsection{Acoustic Field Patterning}
	To generate the patterned acoustic fields, we employ a two-step approach: first, we explicitly define a source condition based on the summation of complex weights associated with heuristically-weighted individual focal spots [\cref{fig:FocusingSteps}(a--c)]. 
	Then, we use this source condition as an initial guess for a least-squares optimization problem [\cref{fig:FocusingSteps}(d)].
	The process is repeated for each frequency component in the desired bandwidth, and the source conditions summed to generate the final transmit signal. 

	\subsubsection{Focal Field Superposition}
	\label{sec:FocalFieldSuperposition}
	In this step, the target field is first binarized, and the centerline of each simply connected region is identified via skeletonization. 
	Then, a weighted adjacency matrix is computed from the centerline nodes and the longest path between endpoints is chosen as representing the centerline.
	Next, the centerline curve is sampled at \SI{400}{\micro\meter} spacing and the gradient of the curve each point is computed.
	Then, the intersection of the aperture and a line oriented along the gradient and intersecting the centerline point is computed; active elements for this point are those that satisfy a specified $F\#$.
	Finally, to obtain the amplitude and delay for each element for that focal spot, a 2D is defined via angular spectrum backpropagation to the source plane, and then sampled along the active aperture, apodized with a Tukey window (cosine fraction of 0.25).
	This process is repeated for all focal points, and their complex amplitudes are summed.
	The complex amplitude of the field $u_{0}(\boldsymbol{r}')$ encodes the initial guesses for the amplitudes and delays ($\operatorname{arg}{u_{0}}/\omega$) for that frequency.
	
	\subsubsection{Field Amplitude Optimization}
	\label{sec:FieldAmplitudeOptimization}
	Once the initial guess for the complex apodization is computed from the focal field superposition, we employ an amplitude optimization pattern to better match the desired target.
	The field based on the initial source condition is propagated to the field in front of the array via \cref{eqn:FieldProjection}.
	As discussed in \cref{sec:AttainableSubspace}, we are primarily concerned with the amplitude of the field.
	As phase-insensitive optimization can challenge convergence, at each iteration, we store the phase $\phi_{j}$ and apply this to the target field, such that our target field is $|\boldsymbol{p}_{\mathrm{target}}|e^{i\phi}$; note that such an optimization is mathematically equivalent to \cref{eqn:Attainability}.
	In addition, we employ two regularizations: first, a smoothness penalty is applied to ensure amplitude and phase variations are not extreme, and an initialization weight that prevents extreme digression from the initial guess $u_{0}$.
	Full details of the optimization process are given in the Supplementary Material (\cref{sec:FieldOptimizationAlgorithm}).
	As the pulse duration $T$ comprises many cycles, optimization problem is performed for each frequency independently, as $\|\sum_{n}{p(\omega_{n})}\|^{2} \simeq \sum_{n}{\|p(\omega_{n})\|^{2}}$ for $T \gg 1/\max\omega_{n}$.
	
	\subsection{Simulations}
	To validate the ability of the computed source conditions to reproduce the target field, we conducted numerical simulations using the open source MATLAB toolbox k-Wave.\cite{treeby_k-wave:_2010}
	For all simulations, we model an L7-4 array transducer (128~elements, pitch \SI{298}{\micro\meter}, center frequency \SI{5.2}{MHz} bandwidth \SI{67}{\percent}).
	A tissue-like homogeneous medium was assumed (sound speed \SI{1500}{m/s}, density \SI{1000}{kg/m^3}, attenuation of \SI{0.1}{dB/cm/MHz^{1.5}}, and nonlinear parameter $B/A=$~6).
	The spatial ($\Delta x = \Delta z = \SI{100}{\micro\meter}$) and temporal ($\Delta t = \SI{20}{ns}$) steps were chosen to support the bandwidth of the transducer at a Courant-Friedrichs-Lewy (CFL) number of 0.3.
	Simulations of the push were implemented using \texttt{kspaceFirstOrder2D}, including subsampling and off-grid weighting via the \texttt{kWaveArray} class.
	The average acoustic intensity was computed at each point in the computational domain (\SI{5.0}{cm}$\times$\SI{5.0}{cm}).
	This acoustic intensity was then converted to an acoustic radiation force per unit volume $\boldsymbol{f} = 2\alpha \boldsymbol{I}/c$, and subsequently converted to an initial velocity condition:
	\begin{align}
		v_{j}
		&=
		\frac{f_{j}\Delta x_{j}}{2\rho c}\,.
	\end{align}
	The elastic propagation was modeled using k-Wave's \texttt{pstdElastic2D} with shear wave speed \SI{1.5}{m/s}.
	
	\subsection{Experiments}
	To demonstrate that PAID fields could be realized practically, we conducted \textit{in vitro} and \textit{in vivo} experimental validation.
	A Vantage NXT 256 (Verasonics Inc., Kirkland, WA USA) was connected to an L7-4 array (Philips ATL).
	Because the Verasonics pulser comprises three voltage levels, the computed continuous waveforms were converted to specify a transmit voltage ($\pm V$ or 0) at each \SI{2}{ns} clock cycle.
	Briefly, the continuous transmit signal for each element was normalized and then filtered with a moving root-mean-square averaging filter with a kernel of one period (at the center wavelength) to find the signal envelope.
	Then, the amplitude and sign of the signal at the center of each window was sampled.
	The signal amplitude was then converted to a local pulse width, with dithering (i.e., probabilistic rounding) applied to non-integer numbers of clock cycles.
	Thus, the pulse width equal to a full half period for maximum transmit amplitudes, two clock cycles for transmit amplitudes one tenth of the maximum, and 0 otherwise. 
	As the \texttt{cStates} transmit profile within the Verasonics software is limited to $2^{10}$ words in memory, all pulses were programmed to be \SI{200}{\micro\second} in length, and repeated for three consecutive transmit events, for an effective push duration of \SI{600}{\micro\second}. 
	
	To benchmark the performance of the PAID push beams, we also implemented conventional focal push beams via \texttt{cStates} encoding.
	To normalize the push beam energy between the candidate methods, the high voltage level for transmit normalized to the largest relative cumulative ``on'' time $\tau$ of any of the transmitting elements [i.e., $\tau = \operatorname{max}{\sum_{t}|s_{n}(t)|}$].
	Thus if the voltage setting for the PAID push was $V_{\mathrm{PAID}}$,  then that for the focused push would be $(\tau_{\mathrm{PAID}}/\tau_{\mathrm{foc}})V_{\mathrm{PAID}}$.
	
	For the SWE measurements reported, a conventional tracking and post-processing pipeline was employed, after Cihan et al.\cite{cihan_robust_2024}
	Shear propagation was tracked with a 3 plane-wave sequence (\SI{-3}{\degree}, \SI{0}{\degree}, \SI{+3}{\degree}) at \SI{4.3}{kHz} frame rate.
	The complex tracking IQ data were angle-compounded and converted to axial particle velocity using a one-lag Kasai phase-shift estimator with temporal ensemble averaging and spatial smoothing. 
	To improve SNR, particle velocity estimates from 10 repeated acquisitions were averaged before further processing. 
	The averaged velocity data were temporally upsampled by a factor of 5, bandpass filtered between \SI{100}{Hz} and \SI{750}{Hz}.
	Next, directional filtering was employed to separate the signals into left- and right-ward traveling components. 
	Following 3D spatiotemporal smoothing (5~pixels$\times$5~pixels$\times$3~frames), a Radon-sum estimator\cite{rouze_robust_2010} was used to obtain the final shear wave speed estimation (windows were \SI{75}{\micro\meter} by \SI{1.2}{ms}, with 128 candidate shear wave speeds between \SI{0.5}{m/s} and \SI{7.0}{m/s}).
	
	\section{Results}
	
	\subsection{Characterization of Projection and Effort}
	\begin{figure}[!htb]
		\centering
		\includegraphics[width=0.55\linewidth]{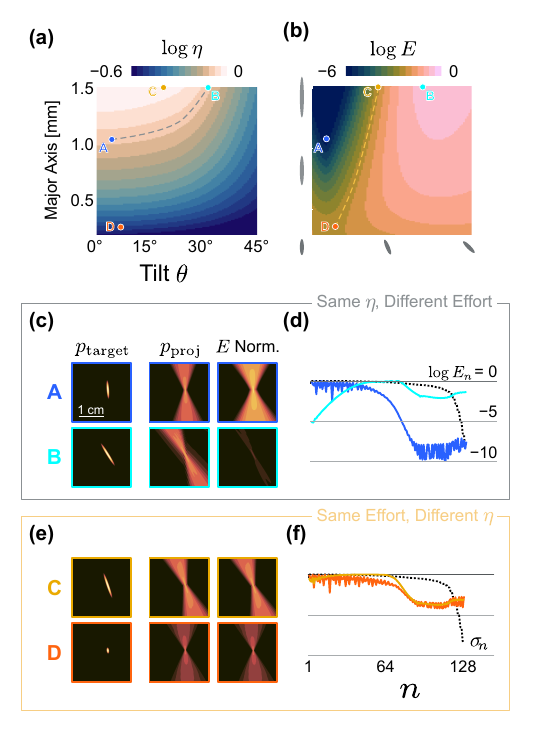}
		\caption{Projection and Effort Parameters Inform Field Design %
			\textbf{(a)}~Attainability metric $\eta$ and %
			\textbf{(b)}~effort parameter $E$ for a Gaussian intensity distribution with major axis standard deviation $s$ and angle $\theta$ at \SI{5}{MHz} with an L7-4 array.
			\textbf{(c)}~Target, projected, and effort-weighted fields for points A and B from (a). %
			\textbf{(d)}~Required effort $\|U_{n}^{\dagger}\boldsymbol{p}_{\mathrm{target}}\|^{2}/\sigma_{n}^{2}$ for each mode $n$ fields A (blue) and B (teal) from (a).
			The dashed black line are the relative magnitudes of the singular values $\sigma_{n}$.
			\textbf{(e)}~Target, projected, and effort-weighted fields for points C and D from (a). %
			\textbf{(f)}~Required effort for each mode for target fields C (gold) and D (orange) indicated in (a).
		} %
		\label{fig:FieldDesign}
	\end{figure}
	The complementary quantifications offered by the projection and effort metrics $\eta$ and $E$ are illustrated in \cref{fig:FieldDesign} for typical focused field shapes.
	Each metric was computed for target Gaussian amplitude distribution from an L7-4 array at a focal depth of \SI{25}{mm} at \SI{5}{MHz}.
	The standard deviation of the major axis was varied from 1 to 5 wavelengths, and the orientation with respect to vertical from \SI{0}{\degree} to \SI{45}{\degree}.
	\Cref{fig:FieldDesign}(c) illustrates two cases A (blue) and B (teal) with comparable projections $\eta$, as indicated in \cref{fig:FieldDesign}(a-b).
	And indeed, the fields appear to have similar fidelity to the target.
	However, their relative efforts [\cref{fig:FieldDesign}(b)] differ substantially: evidently, target B requires high weighting of higher-order modes whose singular values are small [\cref{fig:FieldDesign}(d)].
	Thus, when generated with comparable effort, the realized field B has amplitude roughly \SI{30}{dB} lower for the same drive amplitude.
	
	Conversely, \cref{fig:FieldDesign}(e) illustrates two cases C and D with comparable required efforts $E$, but different projection $\eta$ as indicated in \cref{fig:FieldDesign}(a-b).
	Here, when normalized to effort, both fields are achieved with comparable intensity (C is slightly higher, as it demands nearly uniform weighting across modes up to about $n = 64$ [\cref{fig:FieldDesign}(f)].
	However, $\eta$ is lower for target D than for C, as the projected field C more closely matches the elongated target, compared with the compact focal spot demanded by D.
	
	\subsection{Selection of PAID Parameters for Curved Push Pulse}
	\begin{figure}[!htb]
		\centering
		\includegraphics[width=0.55\linewidth]{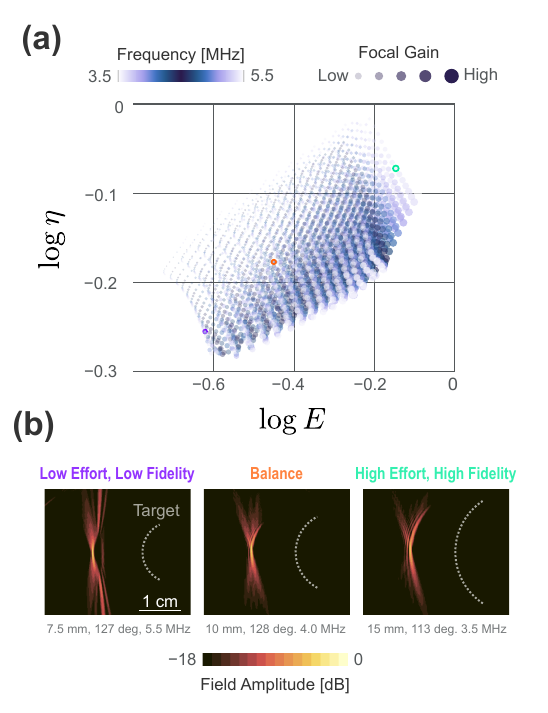}
		\caption{Curved Push Field Design. %
			\textbf{(a)}~Effort $E$ and attainability values $\eta$ for curved push fields generated with the L7-4 array, with radius of curvature $R$ from \SI{7.5}{mm} to \SI{15}{mm} and angular extent $\Theta$ from \SI{90}{\degree} to \SI{150}{\degree}. 
			The normalized focal gain (marker size) is approximated by $R\Theta^{2}$, and the color of the marker indicates the frequency's distance from the probe's center frequency. %
			\textbf{(b)}~Resulting fields from \cref{eqn:FieldProjection} for the indicated cases in (a), with source amplitude normalized to the effort $E$.
			Dashed white lines indicate the shape of the target fields (offset laterally for visibility).}
		\label{fig:CurvedDesign}
	\end{figure}
	To illustrate the utility of $E$ and $\eta$ in designing a field for shear focusing, we compute their values for target curved intensity distributions for frequencies across the bandwidth of the L7-4 array, for varying radii of curvature $R$ and angular span $\Theta$.
	\Cref{fig:CurvedDesign}(a) maps the resulting metrics, where the marker color indicates the proximity of the frequency to the probe's center frequency (\SI{5.2}{MHz}), and the marker's size represents the focusing gain $R\Theta^{2}$.
	Representative cases are shown in \cref{fig:CurvedDesign}(b): the low effort case (left) relies largely on modes with larger singular values $\sigma_{n}$, and thus has the highest amplitude; however, its fidelity as quantified by $\eta$ is low and the target is not well reproduced.
	Conversely, the high effort case (right) has larger effort at higher singular valus $\sigma_{n}$ (relative amplitude , but is fundamentally closer to the span of $U$ and thus is reproduced more accurately, albeit with lower amplitude (0.59).
	The balanced case has slightly reduced amplitude compared to the low effort case (0.81), but also higher fidelity at moderate focusing gain.
	This balanced design was therefore chosen to evaluate shear wave focusing.
	\begin{figure}[!htbp]
		\centering
		\includegraphics[width=0.65\linewidth]{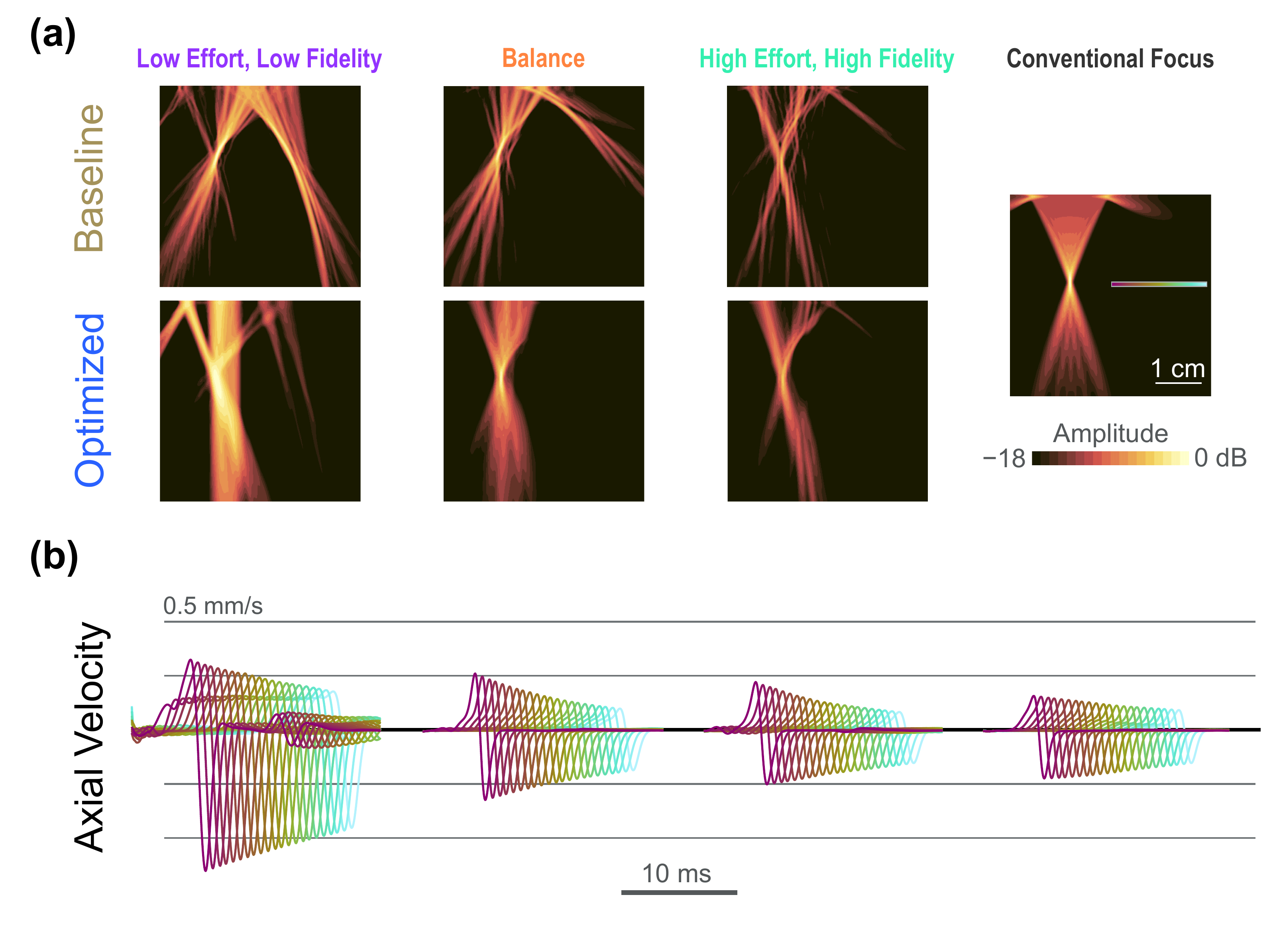}
		\caption{Optimized Curved Push Increases Velocity Amplitude \textit{In~Silico}. 
			\textbf{(a)}~Simulated Baseline (top) and optimized (bottom) push beam fields for the candidate fields from \cref{fig:CurvedDesign}(b), and a conventionally focused field.
			\textbf{(b)}~Resulting axial velocity traces along the indicated lateral positions due to shear wave propagation.}
		\label{fig:ShearWaveformsSim}
	\end{figure}
	
	\Cref{fig:ShearWaveformsSim} illustrates the these candidate fields in simulation.
	In their naive implementation [top row of \cref{fig:ShearWaveformsSim}(a)] the low-$E$ case achieved higher amplitudes, but even with optimization, the target distribution was not well approximated. 
	Conversely, the highest fidelity field more closely resembled the target (particularly after optimization), but at lower total amplitude.
	While all curved $p_{\mathrm{target}}$ push fields achieved improved velocity amplitudes compared to the conventionally focused case at \SI{4}{MHz} [\cref{fig:ShearWaveformsSim}(b)], the highest amplitude also included artifactual components due to shear wave generation outside the target source.
	Thus we proceed with the balanced case for experimental realization of focused push beam.
	
	\subsection{Shear Wave Elastography}
	\begin{figure}[!htbp]
		\centering
		\includegraphics[width=0.95\linewidth]{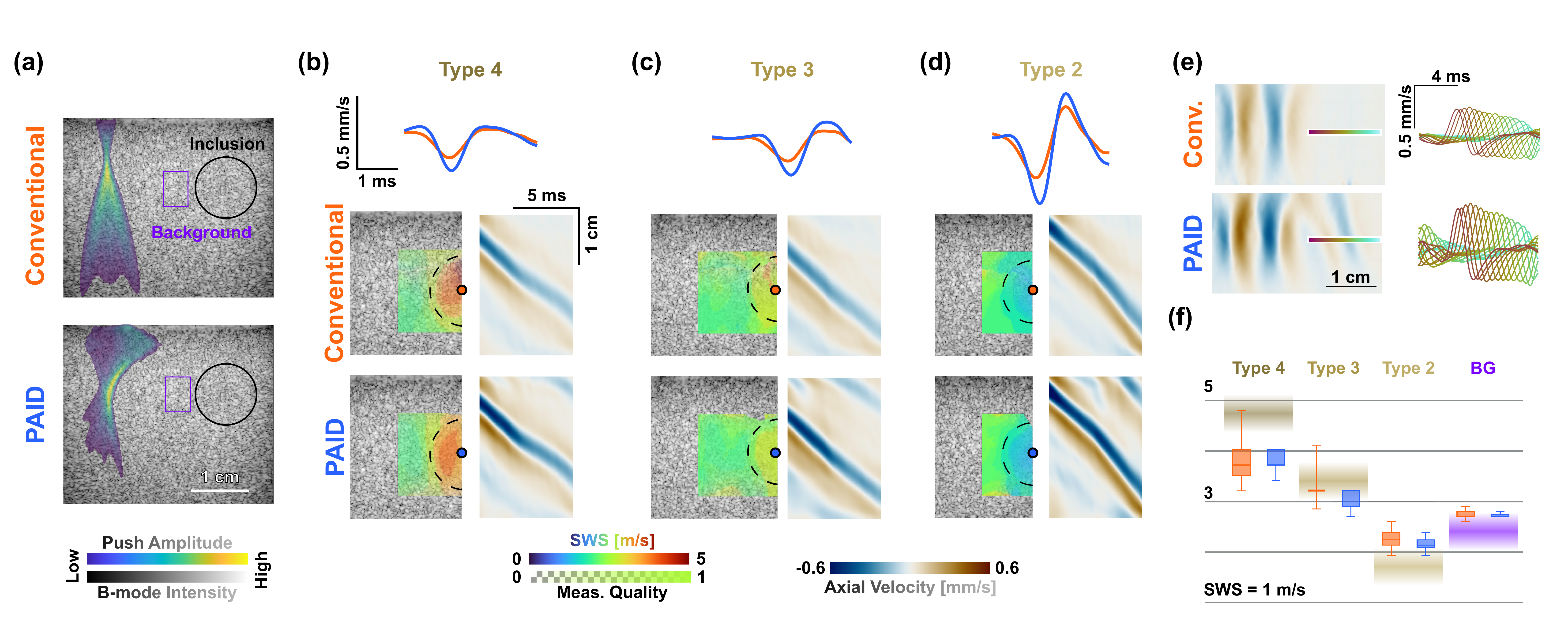}
		\caption{Focused Push Pulses Increase Shear Wave Amplitude \textit{In Vitro}. 
			\textbf{(a)}~Simulated intensity distributions for conventionally focused (top) and PAID curved push beams. 
			\textbf{(b--d)}~Measured particle velocity waveforms at the inclusion center (top), the resulting shear wave speed map and axial velocity at that depth for (b)~Type IV, (c)~Type III, and (d)~Type II spherical inclusions for PAID and conventional push pulses (left column), and shear waveforms along the lateral portion of the map at the axial depth of the inclusion center ($z = \mathrm{const.}$).
			\textbf{(e)}~Initial measured shear particle velocities for conventional (top) and PAID curved (bottom) push beams.
			The time waveforms along the indicated horizontal positions are shown at left.
			\textbf{(f)}~Distribution of shear wave speed estimates in each inclusion and background ROI for the conventional (orange) and PAID (blue) push beams. 
			The shaded regions indicate the manufacturer-provided ground truths and standard deviations.
		}
		\label{fig:ShearWaveResults}
	\end{figure}
	\Cref{fig:ShearWaveResults} shows shear wave speed maps for each push beam type, for Type II, III, and IV inclusions.
	Compared to the conventional focusing, elastograms from the curved push beam from PAID demonstrated reduced RMSE (\SI{16.7}{\percent} vs \SI{15.2}{\percent}), reduced coefficient of variation within the inclusion (\SI{8.1}{\percent} vs \SI{5.8}{\percent}) and background (\SI{3.0}{\percent} vs \SI{1.4}{\percent}), and improved contrast-to-noise ratio (\SI{12.2}{dB} vs \SI{8.6}{dB}).
	The initial shear particle velocities indicated generation of the the curved wavefront, with modest focal gain evident in the time series waveforms [\cref{fig:ShearWaveResults}(e)].
	While the shear wave speed estimates themselves were not statistically significant [\cref{fig:ShearWaveResults}(f), $p = 0.125$], those obtained via the curved measurement had slightly lower variability (median standard deviation was reduced by \SI{0.040}{m/s}, $p = 0.063$).
	The more consistent results may be attributed to shear waveform higher SNR: the shear wave amplitudes were significantly higher due to the PAID focused push pulse compared to conventional push pulse (median difference across all ROI pixels \SI{0.21}{mm/s}, $p = 0.031$); see top row of \cref{fig:ShearWaveResults}(b--d).
	
	\section{Discussion}
	In this work, we have described and evaluated metrics toward the design of patterned acoustic intensity distributions, an approach toward optimizing their generation, and demonstrated their application in focusing shear waves to enhance shear wave elastography measurements.
	Through a principal component analysis of the Green's function field projection operation [\cref{eqn:FieldProjection,eqn:SingularVectorSummation}] target fields could be evaluated with respect to the normal modes of the geometry.
	The attainability index $\eta$ was shown to quantify the how closely a desired field lies to the mathematical space of these modes, while the effort index captures its reliance on modes with low singular values (\cref{fig:FieldDesign}).
	These metrics capture the design trade-offs, and intuitively mapped to qualities of the resulting fields when generating a curved radiation force push-pulse (\cref{fig:CurvedDesign}).
	This design process established a balanced target that, when generated and optimized (\cref{fig:FocusingSteps}), achieved higher shear particle velocities than conventional focused push \textit{in silico}, while reducing artifacts from off-target shear wave generation (\cref{fig:ShearWaveformsSim}).
	Finally, we implemented this push on a Verasonics system and demonstrated improved SNR and shear wave speed contrast \textit{in vitro} (\cref{fig:ShearWaveResults}).
	
	This study has several limitations.
	First, the forward projection operation \cref{eqn:FieldProjection} presumes a homogeneous propagation medium, and thus estimation of the field modes (and thus the metrics  $\eta$ and $E$) in more complex geometries would be degraded. 
	This could be addressed via fast amplitude and phase focusing corrections based on a known speed-of-sound distribution;\cite{schoen_heterogeneous_2020} while this field is typically not known \textit{a priori}, active recent work in sound-speed inversion suggests this correction is feasible.\cite{bezek_pulse-echo_2026}
	Additionally, the optimization procedure relied on a linear operator to identify the source condition for the push field, rather than for the resulting shear field. 
	Future work will explore integration of the shear propagation itself into the forward model, to identify source that achieve the target shear wave amplitudes directly.
	Additionally, the experimental implementation has several compromises: first, the arbitrary transmit waveforms required for PAID beams may only be approximated due to the nature of the Verasonics tri-state voltage switch; more sophisticated algorithms could help realized fidelity when true arbitrary excitations are not available.\cite{smith_width-modulated_2013}
	Second, drive voltage limitations required a transmit voltage normalization and thus mechanical indices below regulatory limits; higher voltages would allow more meaningful normalization without significant risk to probe element damage.\cite{schoen_increased_2025}
	Finally the beam design space does not account for viscosity, which may appreciably influence the ideal propagation and tracking of shear waves,\cite{tehrani_combining_2025,wightman_shear_2026} factors that were investigated more rigorously in concurrent work on \textit{in situ} focusing push beams.

	Still, the framework developed herein has demonstrated efficacy in designing push pulses for focused shear waves, whose resulting shear wave speed estimates in turn had higher SNR and lower variability than those obtained with a conventionally-focused push pulse.
	The method is agnostic to dimensionality and transducer geometry, and thus could be used for diverse applications, e.g., to design fields to reduce off-target amplitudes\cite{hasslberger_rapid_2026} or improve control for ultrasound-mediated particle manipulation.
	
	\section{Conclusion}
	In this work, we have introduced PAIDs as a framework for designing spatially structured acoustic radiation intensities. 
	By representing acoustic propagation as a finite-aperture linear operator, we defined complementary measures of attainability and effort that describe both the fidelity with which a target field can be generated, and its reliance on weakly coupled field modes. 
	We demonstrated that this framework may be used to design a curved acoustic push field to generate focused shear-wave propagation \textit{in situ}. 
	Numerical results showed that selecting a field that balanced attainability and effort increased shear-wave amplitude while limiting off-target wave generation.
	Experimentally, the resulting PAID push produced greater shear-wave amplitudes than conventional focusing and improved the quality and consistency of shear-wave speed estimates.
	
	\section{Acknowledgment}
	The authors thank Wren Wightman and John Cormack for helpful discussions.
	Large language models were used for literature review and to improve efficiency of the optimization routines (ChatGPT 6.0 Luna and 6.2 Sol), and to copyedit the manuscript and associated \LaTeX{} formatting (Microsoft Copilot).
	
	\clearpage
	\section*{Supplementary Material}
\addcontentsline{toc}{section}{Supplementary Material}

\setcounter{section}{0}
\renewcommand{\thesection}{S-\arabic{section}}
\renewcommand{\theHsection}{supplement.\arabic{section}}
\counterwithin{figure}{section}
\counterwithin{table}{section}
\counterwithin{equation}{section}
\newcommand{\Id}{\text{\normalfont\bfseries\itshape 1}}

\section{Field Optimization Algorithm}
\label{sec:FieldOptimizationAlgorithm}

Here, we give a concise overview of the optimization process used to refine the source condition (\cref{sec:FieldAmplitudeOptimization}).
Boldface for vectors is omitted for readability: in this section, $p$, $p_{\mathrm{target}}$, and $a_t$ are vectors specifying the field at all $N_{x}N_{z}$ grid points, $u$ is the vector of complex source conditions (normal particle velocities) of the $N_e$ array elements, and $[x]_m$ denotes the $m$th entry of a vector $x$.
As in the main text, $(\cdot)^{\dagger}$ denotes the conjugate transpose, $\odot$ denotes element-wise multiplication, and $\|\cdot\|$ denotes the Euclidean norm.
All quantities correspond to a single frequency component; the procedure is repeated independently for each frequency component in the transmit bandwidth (in the experimental case, 11 frequencies were evenly spaced across \SI{30}{\percent} bandwidth about the center frequency; components whose errors did not converge were excluded).

First, we define
\begin{enumerate}
    \item The initial guess for the source condition $u_{0}$, computed from the focal point superposition (\cref{sec:FocalFieldSuperposition}).
    \item The propagation matrix $H \in \mathbb{C}^{N_{x}N_{z}\times N_{e}}$ from \cref{eqn:FieldProjection,eqn:2DGreensFunction}.
    \item The target amplitude $a_t = |p_{\mathrm{target}}|$ (\cref{sec:AttainableSubspace}) and its support $\Omega = \{m : [a_t]_m > 0\}$, which comprises $N_{\Omega}$ grid points.
    \item Regularization and weighting parameters:
    \begin{itemize}
        \item Weight $\lambda_{\mathrm{init}}$, which penalizes deviation from the initial guess $u_{0}$.
        \item Weight $\lambda_{\mathrm{smooth}}$, which enforces smoothness of the complex values of $u$ across the aperture via the matrix $D$.
        \item Weight $\lambda_{\mathrm{var}}$, which penalizes variation of the field error across the target support $\Omega$ via the operator $P$.
        \item Background weight $w_{\mathrm{bg}}$, which sets the penalty on off-target field relative to on-target fidelity via the matrix $W$.
    \end{itemize}
\end{enumerate}

In the above, $D \in \mathbb{R}^{N_{e}\times N_{e}}$ is a square second-difference (smoothing) matrix comprising 2 along the diagonal ($D_{nn} = 2$) and $-1$ on the immediate super- and subdiagonals ($D_{n+1,n} = D_{n,n+1} = -1$):
\begin{align}
    D
    &=
    \begin{pmatrix}
         2 & -1 &  0     &  0 & \hdots & 0 \\
        -1 &  2 & -1     &  0 & \hdots & 0 \\
         0 &    & \ddots &    &        & \vdots \\
         \vdots & & & & 2 & -1 \\
         0 & & \hdots & & -1 & 2
    \end{pmatrix}\,.
    \label{eqn:SmoothingMatrix}
\end{align}
For any $u$,
\begin{align}
    u^{\dagger}Du
    =
    \sum_{n=1}^{N_{e}-1}\left|[u]_{n+1}-[u]_{n}\right|^{2}
    +
    \left|[u]_{1}\right|^{2}
    +
    \left|[u]_{N_{e}}\right|^{2}\,,
\end{align}
so $D$ penalizes differences between adjacent elements (and, through the last two terms, the weights of the two end elements).

The relative weighting of on-target and off-target fields is set by the sparse diagonal matrix $W \in \mathbb{R}^{N_{x}N_{z}\times N_{x}N_{z}}$,
\begin{align}
    W_{mm} = \begin{cases}
        1 & m \in \Omega\\
        w_{\mathrm{bg}} & \text{otherwise}
    \end{cases}\,,
    \label{eqn:WeightDef}
\end{align}
so that $w_{\mathrm{bg}}$ defines how strongly off-target field is penalized relative to a the on-target regions.
Uniformity across the target is promoted through the operator $P \in \mathbb{R}^{N_{\Omega}\times N_{x}N_{z}}$, which extracts the entries of a field on $\Omega$ and subtracts their mean:
\begin{align}
    Px = x_{\Omega} - \operatorname{mean}\left(x_{\Omega}\right)\,,
    \label{eqn:VariationOperator}
\end{align}
where $x_{\Omega} \in \mathbb{C}^{N_{\Omega}}$ contains the entries $[x]_m$ for $m \in \Omega$.

The optimization then proceeds iteratively, starting from $u_{0}$.
At each iteration $j$, the phase of the field generated by the current source condition $u_{j}$,
\begin{align}
    \phi_{j} = \arg\left(Hu_{j}\right)
    \label{eqn:PhaseUpdate}
\end{align}
is applied to the target amplitude to form the target field $p_{\mathrm{target},j} = a_t \odot e^{i\phi_{j}}$, i.e., the target phase $\phi_t$ of the main text is updated at each iteration.
The objective function $\mathcal{L}_{j}$ to be minimized is then
\begin{align}
    \mathcal{L}_{j}(u)
    &=
    \left\| W^{\frac12}\left( Hu - p_{\mathrm{target},j} \right)\right\|^{2}
    +
    \lambda_{\mathrm{var}}\left\| P\left( Hu - p_{\mathrm{target},j} \right)\right\|^{2}
    \nonumber \\
    &\hspace{1cm}
    +
    \lambda_{\mathrm{smooth}}\,u^{\dagger}Du
    +
    \lambda_{\mathrm{init}}\left\| u - u_{0}\right\|^{2}\,.
    \label{eqn:Objective}
\end{align}
The first two terms may be combined as $\left(Hu - p_{\mathrm{target},j}\right)^{\dagger}M\left(Hu - p_{\mathrm{target},j}\right)$, where
\begin{align}
    M = W + \lambda_{\mathrm{var}}P^{\dagger}P\,.
    \label{eqn:MDef}
\end{align}
Setting the gradient of \cref{eqn:Objective} with respect to $u^{*}$ to zero gives the least squares problem to be solved for the updated source condition:
\begin{align}
    A\,u_{j+1} &= b_{j}\,,
    \label{eqn:OptimizationFinalStep}
\end{align}
where
\begin{align}
    A &= H^{\dagger}MH + \lambda_{\mathrm{smooth}}D + \lambda_{\mathrm{init}}\Id_{N_{e}}\,,
    \label{eqn:SystemMatrix}\\
    b_{j} &= H^{\dagger}M\,p_{\mathrm{target},j} + \lambda_{\mathrm{init}}u_{0}\,,
    \label{eqn:RightHandSide}
\end{align}
and $\Id_{N_{e}}$ is the $N_{e}\times N_{e}$ identity matrix.
Because $A$ does not depend on $j$, it is computed once outside the loop, and \cref{eqn:OptimizationFinalStep} is solved directly at each iteration (in our case, via \texttt{A\textbackslash b} in \textsc{matlab}).
Iteration was stopped when the relative change in $u$ falls below the tolerance $\delta$, or after $K$ iterations.
A sketch of the implementation is given in \Cref{alg:FieldOptimization}, and the parameters used in this work are given in \cref{tab:ParamValues}.

\begin{algorithm}[!htbp]
\caption{Alternating-phase optimization of the source condition for a target amplitude}
\label{alg:FieldOptimization}
\begin{algorithmic}[1]
\STATE \textbf{Inputs:} Propagation matrix $H$, initial source condition $u_{0}$, target amplitude $a_t$, background weight $w_{\mathrm{bg}}$, regularization weights $\lambda_{\mathrm{smooth}}, \lambda_{\mathrm{init}}, \lambda_{\mathrm{var}}$, tolerance $\delta$, and iteration limit $K$.
\STATE $\Omega \leftarrow \{m : [a_t]_m > 0\}$.
\STATE Set $D$, $W$, and $P$ from \cref{eqn:SmoothingMatrix,eqn:WeightDef,eqn:VariationOperator}.
\STATE $M \leftarrow W + \lambda_{\mathrm{var}}P^{\dagger}P$ \quad // On-target weight \& uniformity
\STATE $A \leftarrow H^{\dagger}MH + \lambda_{\mathrm{smooth}}D + \lambda_{\mathrm{init}}I_{N_{e}}$.
\FOR{$j = 0, \ldots, K-1$}
    \STATE $\phi_{j} \leftarrow \arg\left(Hu_{j}\right)$, \quad
           $p_{\mathrm{target},j} \leftarrow a_t \odot e^{i\phi_{j}}$.
    \STATE $b_{j} \leftarrow H^{\dagger}M\,p_{\mathrm{target},j} + \lambda_{\mathrm{init}}u_{0}$.
    \STATE Solve $A u_{j+1} = b_{j}$ for the updated source condition.
    \IF{$\|u_{j+1} - u_{j}\| < \delta\,\|u_{j}\|$}
        \STATE \textbf{break}
    \ENDIF
\ENDFOR
\STATE \textbf{Return:} Optimized source condition $u_{j+1}$.
\end{algorithmic}
\end{algorithm}

\begin{table}[!hb]
    \centering
    \caption{Optimization routine parameters}
    \label{tab:ParamValues}
    \begin{tabular}{clc}
        \textbf{Param.} & \textbf{Description} & \textbf{Value} \\ \hline
        $\lambda_{\mathrm{smooth}}$ & Aperture Smoothing            & $10^{-2}$ \\
        $\lambda_{\mathrm{init}}$   & Initial Guess Stabilizer      & $10^{-5}$ \\
        $\lambda_{\mathrm{var}}$    & Target Variation Penalty      & $10^{1}$ \\
        $w_{\mathrm{bg}}$           & Relative Off-Target Penalty   & $0.8$ \\
        $\delta$                    & Stopping Tolerance            & $10^{-7}$ \\
        $K$                         & Maximum Iterations            & $10^{4}$
    \end{tabular}
\end{table}

	\bibliographystyle{IEEEtran-short}
	\bibliography{PAID}
	
\end{document}